%% file: main.tex
\documentclass[preprint,12pt]{elsarticle}
\usepackage[T1]{fontenc}
\usepackage[utf8]{inputenc}
\usepackage{graphicx}
\usepackage{booktabs}
\usepackage{longtable}
\usepackage{tabularx}
\usepackage{ragged2e}
\newcolumntype{Y}{>{\RaggedRight\arraybackslash}X}
\usepackage{algorithm}
\usepackage{algpseudocode}
\floatstyle{ruled}
\restylefloat{algorithm}
\usepackage{array}
\usepackage{amsmath}
\usepackage{xcolor}
\usepackage{url}
\usepackage{float}
\usepackage{placeins}
\graphicspath{{figures/}}
\journal{Journal of Information Security and Applications}

\begin{document}
\begin{frontmatter}

\title{Tuned to Fail: Attacker-Readable Blind Spots from Tuning Public
Detection Rules}

\author[ind]{Sudaroli Dhananjeyan\corref{cor}}
\ead{oli.sudar@gmail.com}
\ead[url]{https://orcid.org/0000-0001-8270-6223}
\cortext[cor]{Corresponding author}

\affiliation[ind]{organization={Independent Researcher (Unaffiliated)},
                  city={Bengaluru}, country={India}}

\begin{abstract}
Security teams add exclusions to detection rules to reduce false alarms. When the
rules are public, an attacker can read these exclusions and may use them to avoid
detection. This paper measures how many exclusions an attacker could use, and how
that number changes over time, in nine years of the public SigmaHQ repository. An
exclusion counts as exploitable only if it passes a four-part test. Two raters
labelled a stratified sample, and 70 of the 198 decided exclusions (35.4\%, 95\%
confidence interval 29\% to 42\%) were exploitable. The figure ranges from 28\% to
57\% depending on how the two sets of labels are combined, and agreement before
adjudication was low ($\kappa$ = 0.29). Bare filenames were exploitable far more
often (59\%) than protected system paths (11\%). The number of exclusions in force
grew over the period, and 86.1\% of the path-based ones at the end need no
privilege to satisfy. A scan of current Windows rules found 139 with a low-cost
form of the pattern. In an isolated lab, two current rules stayed silent when a
program was renamed to a filename listed in the rule. The paper also simulates
expiry dates for exclusions. With a twelve-month limit, 1 of 40 exploitable cases
remains if nothing is renewed. The review cost ranges from about 141 a year, if
nothing is renewed, to 1,230 in the final year, if everything is. Public exclusions
should therefore be treated as security decisions that need regular review.
\end{abstract}


\end{frontmatter}


\input{body}

\end{document}

%% file: body.tex
\section{Introduction}

A detection rule is not finished once it is written. Keeping it useful is
constant work, and the reason is noise. A security operations centre (SOC) sees
far more false alarms than real ones. In one interview study, an analyst put the share of false positives at 99\%, and the authors found that most of these were harmless events that had correctly triggered a rule (Alahmadi et al., 2022). The underlying problem has been understood since Axelsson (2000). A rule that cries wolf too often is worse
than no rule, because analysts stop trusting it. So teams quiet the rule, and
the usual way is to add an exclusion. An exclusion is a filter that stops the
rule from alerting in a case the team has judged harmless. If a rule fires every
time a backup agent touches a protected folder, the team excludes that agent and
the noise stops. Taken one case at a time this is not carelessness. It is a normal response to a heavy workload, and studies of SOC work describe both the strain on analysts and the effort of managing rules (Sundaramurthy et al., 2015; Vermeer et al., 2023).

The trouble is that these exclusions build up. My earlier study, the Exclusion
Ratchet (Dhananjeyan and Kumaran, 2026), followed them across time and found they are added
about 5.4 times faster than they are removed, and that 86.7\% are still in place
three years later. Almost nothing in normal maintenance takes them back out.
Each exclusion is reasonable on its own, but together they accumulate, and they
stay.

This raises the question that drives the paper. If a rule keeps collecting
exclusions, and those exclusions almost never leave, does the pile turn into a
weakness an attacker can use? From the defender's side, an exclusion is just a
harmless case the rule ignores. From the attacker's side, an exclusion that
stays is a standing, documented way around the rule. The Exclusion Ratchet
measured how long exclusions last and how easy their paths are to reach. It did
not ask whether an exclusion is actually usable by an attacker who still has to
carry out the attack, or whether that usable set grows over time. Those are the
questions I answer here.

A single example shows how an exclusion becomes a blind spot. A popular Sigma
rule looks for renamed system binaries. It fires when a program's real, embedded
name is a sensitive interpreter such as PowerShell, but the file on disk has
been given another name to hide it. This is the classic masquerade (MITRE
ATT\&CK technique T1036.003). These programs also run under their normal names every day, so the rule has a filter that lists those names and ignores them. The weakness is that the filter accepts any listed name for any program. An attacker who reads the
public rule renames PowerShell to a name already on the list, such as
rundll32.exe. The rule built to catch disguised interpreters now stays silent
while one runs. No privilege is needed, there is no exploit against the host, and
there is no probing of the target. The attacker simply copies a filename out of
the rule's own text. I reproduce this end to end in an isolated lab (Section~\ref{sub:labdemo})
and find the same kind of blind spot in rules shipping today (Section~\ref{sub:common}).

The bigger problem is not one bad rule. It is where the rules live. SigmaHQ is
public, and every change to it is tracked and saved. So an attacker does not
need to probe a live system to find the blind spots. They are already written
down in the public history, free to read. The attacker only has to assume that
popular public rules are actually in use, which is a fair assumption. And since
exclusions keep piling up, the blind spots grow in number over time. Normal maintenance rarely removes them. So this is not a bug
in any single rule. It is a side effect of keeping detection rules in the open.

The closest prior work is Uetz et al. (2024). They analysed 292 Sigma rules and found that 129 of them, almost half, could be evaded with simple changes to the command line. They also built a system, AMIDES, that detects such evasions. They point out that public rules carry this risk when an attacker correctly assumes that a victim uses them. This paper differs in three ways. It studies the
exclusion a defender adds on purpose, not the whole rule. It follows the
exploitable surface across nine years instead of a single snapshot, using rule
history that had to be assembled from scratch. And it treats the public git log
itself as the attacker's input, which is free to read, documented, and still
growing.

This paper makes five contributions.

\begin{itemize}
\item \textbf{A new framing, with definitions.} It reframes detection tuning as
an attacker-readable, growing source of evasions, and gives measurable
definitions of an exploitable exclusion, of the evasion surface of a technique
over time, and of the attacker's cost to evade (Section~\ref{sec:define}).

\item \textbf{A measurement of how much is exploitable.} It measures how much of
the surface is genuinely exploitable, using a fixed rubric and two raters, the author and a student, with disagreements settled afterwards. The labels of the second rater are used to test how stable the result is (Sections~\ref{sub:label} and~\ref{sub:exp1}).

\item \textbf{The main result over time.} It shows that the surface grows while the cost to evade reaches its floor early and stays there (Section~\ref{sub:grows}).

\item \textbf{An end-to-end demonstration.} It defeats shipping rules in an
isolated lab, and shows the pattern is common today using an evasion synthesiser
(Sections~\ref{sub:common} and~\ref{sub:labdemo}).

\item \textbf{A tested fix.} It tests exclusion expiry on the same nine years of
history (Section~\ref{sec:expiry}).
\end{itemize}

The paper is organised around four questions. RQ1 asks what fraction of
tuning-induced exclusions are genuinely exploitable, and how that fraction
depends on the attacker's cost (Section~\ref{sub:exp1}). RQ2 asks how the
exploitable surface and the attacker's cost change over nine years (Section~\ref{sub:grows}). RQ3 asks whether the blind spot is real in practice, and how common it
is in the corpus shipping today (Sections~\ref{sub:common} and~\ref{sub:labdemo}). RQ4 asks whether
exclusion expiry actually reduces the surface, and at what operating cost
(Section~\ref{sec:expiry}). A fifth, cross-cutting question, whether the pattern holds beyond a
single ruleset, is answered in Section~\ref{sub:general}. The paper reports seven experiments
in total, and Table 1 lists them and where each appears.

\begin{center}\small
\begin{tabularx}{\textwidth}{@{}>{\centering\arraybackslash}p{0.5cm} Y Y Y@{}}
\toprule
\textbf{\#} & \textbf{Experiment (what it answers)} & \textbf{Method} & \textbf{Headline result} \\
\midrule
1 & Exploitable fraction & Four-part test on a labelled sample of 209 exclusions & 70 of 198 decided items (35.4\%) \\
2 & Statistical hardening & Bootstrap CI on the corpus-wide estimate; Fisher exact test on persistence & 1,971 [1,648--2,299]; persistence not significant ($p\approx$0.38) \\
3 & Inter-rater sensitivity & Recompute the headline under each rater-resolution rule & 28\% (both) to 57\% (either); reported 35.4\% \\
4 & Retrospective fix simulation & Replay nine years under exclusion expiry & 1 of 40 left at 12 months if nothing is renewed; 141 to 1,230 reviews a year \\
5 & Live lab evasion & Isolated Win11 VM + Sysmon; genuine binaries, renamed, rule logic applied offline & Shipping rules defeated; baseline fires, evasive silent \\
6 & Current-corpus scan + synthesiser & Scan today's SigmaHQ; auto-generate an evasive name per matching rule & 139 rules (refined count); evasive name generated for 127 \\
7 & Generalization across rulesets & Run the same scanner on three SigmaHQ rulesets & Pattern recurs: 22\% (Windows), 28\% (threat-hunting), 12\% (emerging-threats) \\
\bottomrule
\end{tabularx}
\end{center}

\textbf{Table 1.} \emph{The seven experiments reported in this paper,
and where each appears in this paper.}

\section{Background and Related Work}

\subsection{Sigma rules and exclusions}

Sigma is a vendor-neutral YAML format for detection rules. A SOC compiles a
Sigma rule into its own SIEM query language, such as SPL, KQL, or EQL. A rule's
detection block names one or more selections, the patterns that should fire,
and, after tuning, one or more filters, the patterns that must not fire. The
rule alerts when a selection matches and no filter does. A typical condition is
written as ``selection and not filter''. A filter is exactly what this paper
calls an exclusion. A few conventions matter here. Values under one key are read
as alternatives. Keys within a block must all hold. A list-valued field is a
single pattern that holds many literals, so a maintainer can widen an allow-list
just by adding one more name. This changes what the rule matches while leaving
its structure untouched. SigmaHQ is the large public repository where these
rules are developed in the open, with full git history. That open history is
what makes both the measurement in this paper and the attack it describes
possible (SigmaHQ, 2024).

\subsection{Related work and the gap it leaves}

Evasion of detection is an old problem, and its history shows what is new here.
Early work showed that an attacker who understands the detector can shape
malicious behaviour to look benign. Wagner and Soto (2002) introduced mimicry
attacks against host-based intrusion detection, and Fogla et al. (2006) extended
the idea to polymorphic blending that slips past anomaly detectors. These
attacks assume the attacker first models or reverse-engineers the detector, and
the cost is the effort of crafting a disguise that fits. The setting in this
paper removes even that cost, because the detector's own exclusions publish the
accepted disguises. The attacker reads them instead of inferring them.

The closest modern study is Uetz et al. (2024). They analysed 292 Sigma rules for
Windows process creation and could evade 129 of them, almost half, with five
simple kinds of change to the command line, such as inserting or replacing
characters. They then used 512 hand-made evasions to test AMIDES, a system that
detects such attempts. Their work shows clearly that evading public rules is
practical. It differs from this paper in two ways. Their evasions change the
command so that the rule's search terms no longer match. They do not study the
exclusions that maintainers add. They also look at the rules at one point in
time, so they do not show how exposure changes as rules are maintained. This
paper looks at both.

A related line of work catalogues the binaries attackers abuse. Signed,
built-in binaries that can be misused are known as LOLBins, and the main
catalogues are the LOLBAS project for Windows (LOLBAS Project, 2024) and
GTFOBins for Unix (GTFOBins, 2024). This literature tells an attacker which
binaries are usable, and this paper draws on it for one of its checks: asking
whether a renamed or relocated binary still performs the action is a LOLBin
question. But these catalogues list the attacker's tools, not the defender's
blind spots.

Another line mines detection repositories, and this paper builds on it while
reading it differently. Long and Evans (2026) give the first longitudinal
account of how Sigma rule content changes, and their prepared pipeline is reused
here; their focus is the defender's evolution of rules, not the attacker's
reading of them. Tyagi (2026) assesses Sigma rules for static quality at a
single moment, which does not capture what a rule stops matching over time.
Vermeer et al. (2022) measure ruleset evolution at the level of whole network-IDS rules, using data from one managed security provider that monitors hundreds of networks. They find that rulesets keep growing and have almost no overlap. Their unit is whether a rule is present, while the unit here is
the content of one rule across its own revisions, and the two can move in
opposite directions. Strom et al. (2020) define the ATT\&CK vocabulary used to
express coverage, and Virkud et al. (2024) show that ATT\&CK labelling is
inconsistent across products, which is why this paper treats tags as
self-reported. Across this line, detection content is read for the defender's
benefit. None reads the change history as an attacker's resource.

A final line explains why exclusions are added, and why they are almost never
removed. The base-rate problem that makes detection hard was formalised by
Axelsson (2000). SOC studies document the volume of low-value alerts (Alahmadi et al., 2022; Yang et al., 2024) and the strain on analysts (Sundaramurthy et al., 2015). The picture is not uniform: practitioners interviewed by Kokulu et al. (2019) did not see false positives as a major issue. Work on alert prioritisation (Wang et al.,
2024) and on managing detection rules (Vermeer et al., 2023; Teuwen et al.,
2025) shows how much effort goes into handling alerts and rules. What appears to be missing is a routine step that later revisits a suppression. That missing
step is the engine of the ratchet measured in the companion study (Dhananjeyan and Kumaran, 2026), and the fix evaluated in Section~\ref{sec:expiry} is designed to supply it.

These lines of work leave a specific and important gap. Evasion research shows
attacks are possible, but treats the detector as a fixed target to be
reverse-engineered. Mining research studies how defenders change their rules,
but reads the artefact only for the defender's benefit. Operations research
explains why exclusions are added, but not what they cost together or what they
expose. None asks what the defender's own published tuning history hands an
attacker, how that exposure changes over time, or how to close it. Table 2
places this paper against the closest studies along four axes: the unit of
analysis, whether the study is temporal, the attacker model it assumes, and what
it measures.

\begin{center}\small
\begin{tabularx}{\textwidth}{@{}Y Y >{\RaggedRight\arraybackslash}p{1.9cm} Y Y@{}}
\toprule
\textbf{Study} & \textbf{Unit of analysis} & \textbf{Temporal?} & \textbf{Attacker model} & \textbf{What it measures} \\
\midrule
Wagner \& Soto (2002); Fogla et al. (2006) & behaviour vs one detector & No & models/reverse-engineers the detector & that mimicry/blending evades IDS \\
Uetz et al. (2024) & search terms of 292 Sigma rules, one snapshot & No & attacker assumes public Sigma rules are in use & 129 of 292 rules can be evaded by changing the command line \\
Long \& Evans (2026) & rule content over time & Yes & none (defender view) & how rule content evolves \\
Vermeer et al. (2022) & presence of whole rules & Yes & none (defender view) & ruleset growth and overlap \\
This paper & tuning-induced exclusions over time & Yes & reads public git, unprivileged & exploitable surface grows, cost stays at its floor; simulated fix \\
\bottomrule
\end{tabularx}
\end{center}

\textbf{Table 2.} \emph{Positioning against the closest related work. Prior work
shows evasion is possible or shows how rules evolve. This paper measures the
attacker-readable, growing surface the defender's own tuning creates, and
evaluates a fix.}

Filling this gap matters on three fronts. For SOC and detection engineers, it
reframes an everyday action, adding an exclusion, as a security decision with a
measurable and lasting cost, and gives them a released tool to audit their own
blind spots. For the maintainers of public detection content, such as SigmaHQ
and Elastic, it identifies a structural risk in the open, collaborative model
they depend on, together with a concrete and low-cost fix. For the research
community, it contributes a reproducible method and released artefacts for
measuring the attacker-readable surface of any detection-as-code ecosystem. This
is the contribution the rest of the paper develops.

\section{Threat Model}

This paper assumes a weak attacker, and shows that even a weak attacker
succeeds. The attacker is external and unprivileged. They run ordinary code on a
host as a normal user. They have no administrator rights and no special access.

\textbf{What the attacker can do.} Their one extra ability is to read the public
SigmaHQ repository and its full version history. That history records, for each
rule, the exclusions its maintainers have added over time. The attacker reads
these exclusions and picks one to satisfy. Nothing else is required.

\textbf{What the attacker knows.} The attacker does not probe the victim. They
get no feedback from the victim's detection stack, and they do not know exactly
which rules a given SOC runs. They rely on one assumption only: that widely used
public rules are in use somewhere in the target population. This assumption is reasonable, but the paper does not measure it.

\textbf{What the attacker wants.} The goal is to carry out a real technique, such
as running a renamed interpreter or a signed proxy binary, while staying under a
rule that would otherwise catch it. The attacker reaches this goal by satisfying
an exclusion the maintainers have already published, not by inventing a new
disguise.

Two choices make the exploitability test stricter. First, the technique must still work. An evasion that forces the attacker
to give up the goal, for example by writing to a location where the payload
cannot run, is not counted as a success. This is the utility-retention
requirement. Second, the rule must have fired without the exclusion. An exclusion
whose removal would not have caught the action is not a blind spot that the
exclusion created, so it is not counted (Section~\ref{sub:exptest}).

\textbf{Public versus deployed rules.} A fair objection is that public rules are
not identical to the rules a SOC actually runs. A SOC may customise rules
locally, and may add other controls such as EDR or application allow-listing.
This paper treats that as a real threat to validity and returns to it in Section~\ref{sec:discussion}. Local changes work in both directions. A SOC may tighten or remove a public exclusion, or add new ones that are not public. The paper therefore measures what an attacker can read in the public rules, not what works against a particular SOC. SigmaHQ is still the shared upstream that many
SOCs inherit and adapt, so the public surface is the attacker's most portable and
lowest-assumption target.

\section{Materials and Methods}\label{sec:methods}

\begin{figure}[htbp]
\centering
\includegraphics[width=\linewidth]{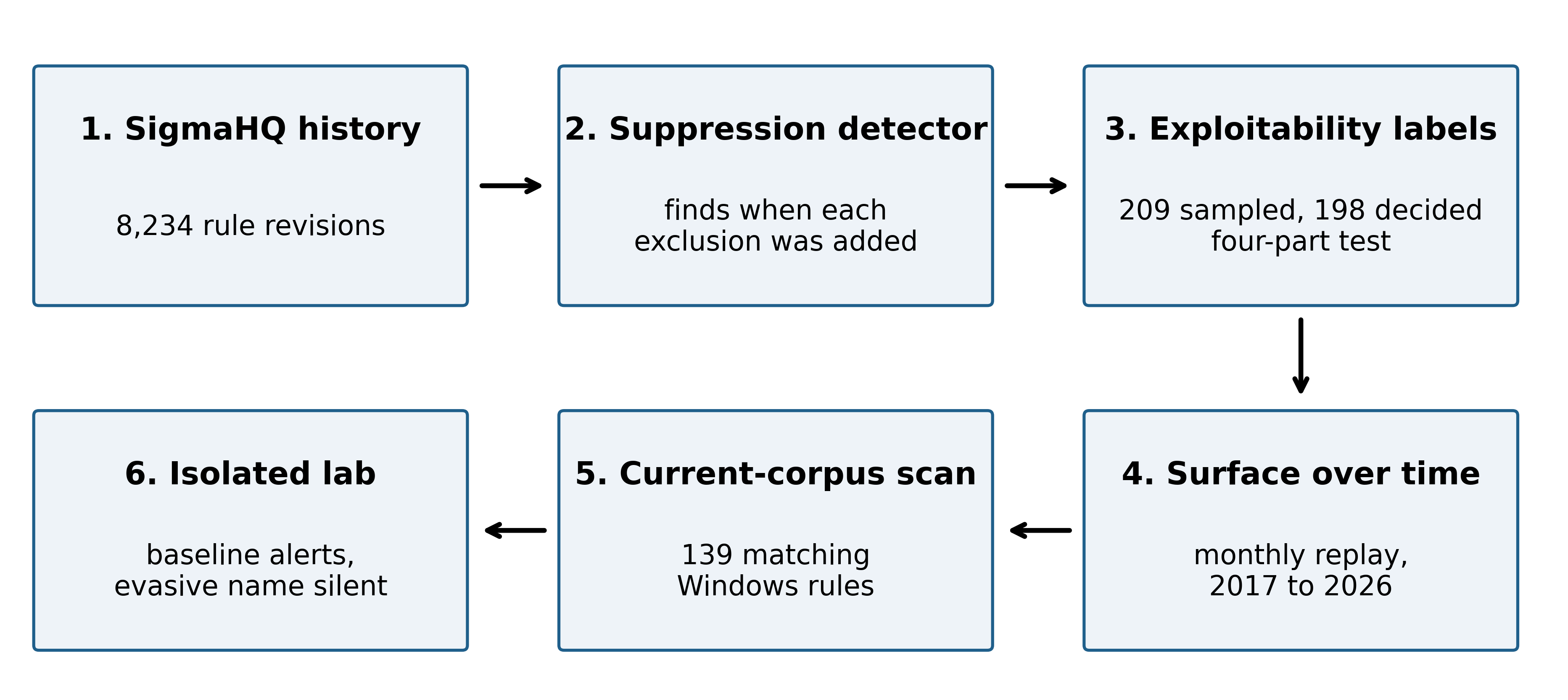}
\caption{The measurement pipeline, from the public rule history to the isolated-lab demonstration. Drawn with code written with the help of Claude (Anthropic).}
\label{fig:1}
\end{figure}

This section does two things. Figure~\ref{fig:1} gives an overview. It first defines when a published exclusion
counts as an exploitable blind spot. It then describes the data and the
procedure used to measure how many such blind spots exist, how exploitable
they are, and how they change over time.

\subsection{Defining an exploitable blind spot}\label{sec:define}

This paper uses three terms that are easy to mix up. Keeping them apart is what
keeps the claims honest.

\begin{itemize}
\item \textbf{Reachable exclusion.} An exclusion that a normal, unprivileged
attacker can satisfy, for example by giving a file the excluded name or writing
it to the excluded path. Reachable means only that the attacker can meet the
filter. It does not yet mean the attack works.
\item \textbf{Exploitable exclusion.} An exclusion that is reachable, where the
attack still works after the filter is met, where meeting the filter does not
force a harmless outcome, and where the rule would have fired if the exclusion
were not there. Only these are real, new blind spots, and this is the strict
sense used throughout the paper.
\item \textbf{Affected rule.} A rule that carries at least one exploitable
exclusion. The number of affected rules is not the number of exploitable
exclusions, and this paper never uses one figure in place of the other.
\end{itemize}

\subsubsection{The exploitability test}\label{sub:exptest}

An exclusion $e$ of a rule $R$ is \textbf{exploitable} only when all four
conditions in Algorithm 1 hold. Each condition rules out a different way of being
misled into counting a blind spot that is not really there.

\begin{algorithm}[htbp]
\caption{Exploitability test for an exclusion $e$ of rule $R$}
\label{alg:expl}
\begin{algorithmic}[1]
\State \texttt{reachable(e)}: an unprivileged attacker can satisfy $e$
\State \texttt{utility\_retained(e)}: the technique still achieves its goal after $e$ holds
\State \texttt{non\_neutralising(e)}: satisfying $e$ does not force a benign outcome
\State \texttt{triggers\_wo\_excl(e)}: with $e$ removed, the action still matches the rule's selection
\State \Return \texttt{reachable(e)} $\wedge$ \texttt{utility\_retained(e)} $\wedge$ \texttt{non\_neutralising(e)} $\wedge$ \texttt{triggers\_wo\_excl(e)}
\end{algorithmic}
\end{algorithm}

The four conditions mean the following.

\begin{itemize}
\item \textbf{Reachable.} A normal attacker can actually meet the filter, by
choosing the excluded filename or writing to the excluded path. If meeting the
filter needs administrator rights, the exclusion is out of reach for this
attacker.
\item \textbf{Utility retained.} After the filter is met, the attack still does
what the attacker wanted. An exclusion that can only be met by giving up the goal
is of no use to them.
\item \textbf{Non-neutralising.} Meeting the filter does not force a harmless
result. Some filters, once satisfied, turn the action into something that no
longer matters, and those do not count.
\item \textbf{Triggers without the exclusion.} If the exclusion were removed, the
same action would still match the rule and raise an alert. This is what proves
the exclusion is the thing hiding the attack. If the rule would not have fired
anyway, the exclusion created no blind spot.
\end{itemize}

The fourth condition guards against counting exclusions that hide nothing. If
the rule would not have fired on the attack anyway, removing the exclusion would
not have caught it. Section~\ref{sub:label} explains how this condition is checked.

A note on what the automated detector can and cannot show. The detector only
flags a \emph{narrowing}, meaning the filter grew while the selection did not. This is a necessary sign that an exclusion was added, but it
is not proof that the exclusion is exploitable. Exploitability is decided by the
four-part test above, applied to a labelled sample (Section~\ref{sub:label}).

\subsubsection{Anchor classes and cost tiers}

An exploitable exclusion is not dangerous in the same way as every other. One
that an attacker can meet for free matters more than one that needs administrator
rights. To capture this, each exclusion is tagged with its \emph{anchor}. The
anchor is the shape of the excluded value, and it sets the attacker's cost to
meet the exclusion.

A bare filename, such as a value ending in \textbackslash rundll32.exe, a path ending with a leading wildcard, which an attacker can recreate inside any folder, or a
user-writable path, such as one under \textbackslash Users, \textbackslash
AppData, or \textbackslash Temp, is \textbf{tier 1}. It is free to meet, because
the attacker simply names or places the file accordingly, with no privilege
needed. A path under a protected location, such as C:\textbackslash
Windows\textbackslash System32, is \textbf{tier 3}. Meeting it needs
administrator write access, unless a signed binary the attacker can abuse already
sits there, which is the living-off-the-land case. Everything in between is
\textbf{tier 2}.

Tagging cost this way lets the paper say more than that an exclusion is
exploitable. It lets the paper say that an exclusion is exploitable \emph{and
this cheap}, which is what turns a static blind spot into one an attacker would
actually prefer. It also lets the later results show that the cheapest blind
spots dominate and keep growing in number, so the attacker's cost stays at its lowest level.

\subsubsection{Evasion surface and cost-to-evade}

The last two definitions are the quantities tracked over time, and they are what
the main result is about. For a technique $t$ at a time $T$, the \emph{evasion
surface} is the number of exploitable exclusions for $t$ that are in force at
$T$. The \emph{cost-to-evade} is the cheapest tier among those in force. Both are
read from the git history month by month across the nine-year window.

In plain terms, the surface counts how many documented ways past a technique's
detection exist at a given moment, and the cost measures how hard the easiest one
is to use. These two numbers are defined here because the paper's central claim
is about how they move together over time: the surface rises while the cost stays at its floor. Pinning them down precisely is what makes that claim measurable later.

\subsection{Data and the measurement procedure}\label{sec:data}

\subsubsection{Corpus and suppression detection}

The data is nine years of the public SigmaHQ history, up to a snapshot of 10 April 2026. It contains 8,234 rule
revisions that change a rule's logic, tracked across rule lineages even when
rules are renamed or moved.

The first task is to find, automatically and across all of this history, the
point at which each exclusion was added. This is what Algorithm 2 does. Doing it
by hand across 8,234 revisions is not feasible, and doing it by eye is not
reproducible, so the paper uses a fixed, mechanical rule instead.

Algorithm 2 works in two steps. First, it puts each rule version into a canonical
form. Every predicate is written as a field, an operator, and a sorted,
case-folded list of values, so that cosmetic edits, reordered lines, and
whitespace do not look like real changes. Second, it compares each version with
the one before it, and marks the revision as adding an exclusion in two cases. Either the number of filter predicates grows, or it stays the same and the number of excluded values inside them grows. In both cases the number of selection predicates must not grow. Selection predicates that match everything are ignored. In plain terms, the rule started ignoring more cases without widening what it looks
for.

\begin{algorithm}[htbp]
\caption{Suppression (exclusion-add) detector}
\label{alg:det}
\begin{algorithmic}[1]
\For{each adjacent pair $(v_{\mathrm{before}}, v_{\mathrm{after}})$ in a rule lineage}
  \State $S_b, S_a \gets$ canonical selection-predicate sets of $v_{\mathrm{before}}, v_{\mathrm{after}}$
  \State $F_b, F_a \gets$ canonical filter-predicate sets (negated in the condition); $L_b, L_a \gets$ number of values they hold
  \If{$|S_a| \le |S_b|$ \textbf{and} ($|F_a| > |F_b|$ \textbf{or} ($|F_a| = |F_b|$ \textbf{and} $L_a > L_b$))}
    \State record a suppression at $v_{\mathrm{after}}$ (field, anchor, literal retained)
  \EndIf
\EndFor
\end{algorithmic}
\end{algorithm}

The detector finds 1,642 revisions that add an exclusion, 503 of them by adding a value to an existing filter, and 304 that withdraw one. Because this test is mechanical and uses only the rule text, its verdict for any
revision is fixed and anyone can reproduce it. The reliability of this step comes
from the definition itself, not from a human judgement. The detector does have
known blind spots. For example, it does not see exclusions written through the
newer standalone Sigma filter objects rather than inline filters. These are
listed as limitations, and are bounded by the period in which those mechanisms
existed.

\subsubsection{Labelling exploitability with two raters}\label{sub:label}

The detector finds where exclusions were added, but it cannot judge whether an
exclusion is exploitable. That judgement needs a careful reading of the rule, so
this step provides one.

From the path-valued exclusions, a stratified sample of 209 items was drawn. The
sample was stratified by anchor class crossed with ATT\&CK tactic, so that cheap
and expensive anchors, and common and rare tactics, are all represented. Two raters labelled the sample with a rubric fixed before labelling began. The first rater was the author, and the second was a student of the author. No AI tool was used to assign either rater's labels. For items 20 to 209, neither rater saw the other's labels. Items 1 to 19 were a pilot, and their labels were already visible to the second rater, so they are not blind. Each item was judged on the first three conditions of Algorithm 1 from the rule text alone. The raters did not judge the fourth condition. It was checked afterwards with a script, for the 70 items labelled exploitable. For each item, the script takes the rule text at the version that was labelled and tests whether one event can match both the rule's selection and the filter that holds the excluded value. All 70 items passed, so the fourth condition did not change the result.

Before adjudication, the two raters agreed with Cohen's $\kappa$ = 0.29. Every
disagreement was then resolved to a single set of adjudicated labels. Of the 69 disagreements, 43 were settled on objective grounds, such as whether a path can be written without privilege. The remaining 23 were judgement calls, which the author settled with the help of an AI model, Anthropic's Claude, and 3 blank labels were filled in. The first rater's original labels were not kept separately after adjudication, so the agreement value cannot be recomputed from the released files. The disagreements were not random noise. Most came from two kinds of item: protected-path exclusions that one rater marked as reachable, and less obvious evasions that the more conservative rater did not credit. Agreement was lowest on whether the attack keeps its utility ($\kappa$ = 0.085). Because ``does the
attack still work'' is a real expert judgement, the paper does not rest on the
adjudicated number alone. Experiment 3 (Section~\ref{sub:exp1}) reports a
sensitivity analysis across different ways of resolving rater disagreements, and
the adjudication is deliberately conservative, which lowers rather than raises
the reported fraction.

\subsubsection{Temporal computation}

The question of how the surface changes over time needs the measurement repeated
at many points in history, so this step replays the git log month by month. For
each month it counts the exploitable exclusions in force, meaning those added on
or before that month and not yet removed, and it records the cheapest tier
available. It does this both for the whole corpus and for each technique.

Two safeguards keep this honest. A control compares the number of exclusions in force with the number of active rules, so that growth is not just a side effect of there being more rules over time. Persistence, meaning how
long exclusions stay in force, is measured with survival analysis, which
correctly handles exclusions that are still present at the end of the window,
following standard time-to-event practice (Klein and Moeschberger, 2003; Royston
and Parmar, 2013).

\subsubsection{The isolated lab (L3): environment and procedure}

Measurement on the git history shows that the blind spots exist on paper. The
last step checks that they are real, by running the evasion against actual rules
in a safe place.

\textbf{Why a separate environment is needed.} The test involves running real
system binaries under changed names, which is exactly what the attack does. This
must not touch any real network or machine. So the work is done in a single
Windows 11 virtual machine that has no network path to anything outside itself.

\textbf{How the environment is built and made usable.} The virtual machine runs
in VirtualBox with 2 virtual CPUs, 6 GB of RAM, a 60 GB disk, and EFI with a
virtual TPM 2.0 so that Windows 11 installs. It is instrumented with Sysmon,
with process-creation logging enabled, so that every process start produces an
event (event ID 1) recording both the file's on-disk name and the binary's
embedded original name. These two fields are the ones the rule compares, so
capturing both is what lets the environment test the rule at all. After setup, a VirtualBox snapshot is taken, so that the machine can be returned to a clean state.

\textbf{The procedure.} The procedure is deliberately harmless. For a target
rule, a genuine, signed Windows binary whose embedded name is in the rule's
selection list is copied to two different filenames: a \emph{baseline} name that
is not on the rule's allow-list, and an \emph{evasive} name that is. Each copy is launched with a harmless command, and the process-start event is recorded at launch. The only difference between the two runs is the filename. The real
rule is then evaluated against the captured event log offline. The Sysmon log is
read and the rule's own logic is applied to it with a script that reproduces the rule's selection and filter. A full Sigma engine was not used. No production SIEM
is trusted, and nothing depends on a vendor's implementation. Nothing malicious
runs, and nothing leaves the virtual machine.

\textbf{How this contributes.} If the baseline run raises an alert and the
evasive run does not, then the blind spot measured on paper is real against the
actual rule. This is the evidence
behind the live-demonstration results.

\section{Results}\label{sec:results}

The companion study, the Exclusion Ratchet (Dhananjeyan and Kumaran, 2026), set the starting
point for this paper. Exclusions are added about 5.4 times faster than they are
removed, and 86.7\% are still in force three years later. That identifies a large
and growing set of standing exclusions. It does not show that any of them can be
used by an attacker. This section tests whether they can.

The section reports seven experiments. Each one is presented the same way:
what it does, what it found, and how it supports the claim that these exclusions
are real, exploitable blind spots. Before the experiments, the whole claim is
stated once as a single story.

\subsection{The blind spot, end to end}

\begin{figure}[htbp]
\centering
\includegraphics[width=\linewidth]{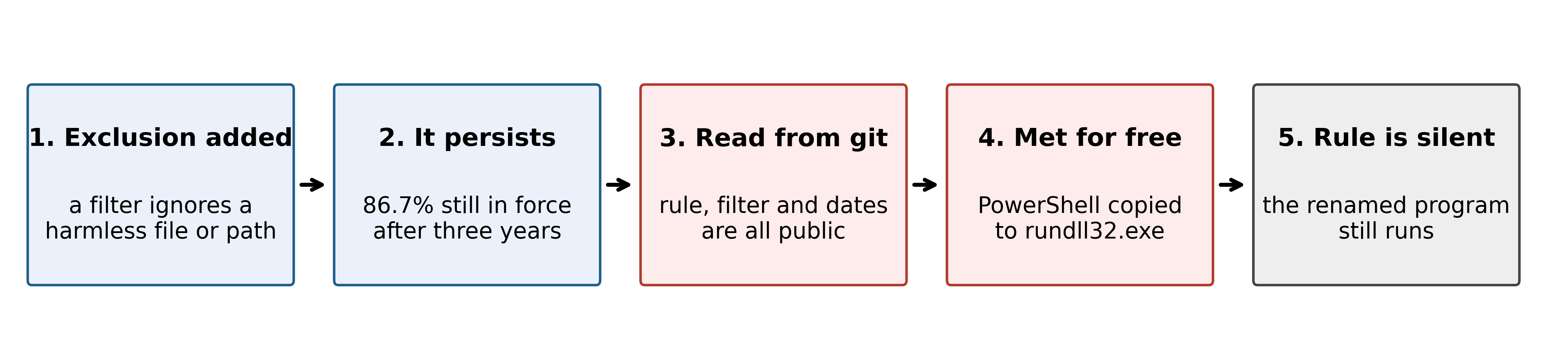}
\caption{The lifecycle of an exclusion-borne evasion: a reasonable, dated exclusion is added, rarely revisited, read from the public git log, satisfied for free, and the rule goes silent while the technique runs, adding one more dated evasion to a growing surface. Drawn with code written with the help of Claude (Anthropic).}
\label{fig:9}
\end{figure}

A blind spot is not a single event. It is a lifecycle, and seeing the whole
lifecycle at once makes the experiments easier to read. Figure~\ref{fig:9} shows the five
stages. The first two stages describe the general pattern. The last three use the rundll32 case that is reproduced in the lab.

\textbf{Stage 1: a reasonable exclusion is added.} A rule keeps alerting on a
harmless program, so a maintainer adds a filter that tells the rule to ignore
that program's filename or path. The noise stops. This is correct and local, and
it lands as a dated commit in the public repository. Some filters are also part of
a rule from its first version. That is the case for the rundll32 example below.

\textbf{Stage 2: it persists.} Such a filter is rarely revisited. As the ratchet
study measured, exclusions are added far faster than they are removed, and most
are still in force years later.

\textbf{Stage 3: the attacker reads it from git.} Because the rule and its full
history are public, the attacker does not probe the victim or guess which rules
are deployed. The reconnaissance is a git log read. The attacker sees what the
rule catches, what it is told to ignore, and the date each ignore-entry was
added.

\textbf{Stage 4: the attacker satisfies it for free.} The excluded value is a
bare filename, a tier-1 anchor, so adopting it costs nothing. The attacker copies
a genuine signed PowerShell to a file named rundll32.exe in a folder they can
already write to, with no privilege needed.

\textbf{Stage 5: the rule goes silent while the attack runs.} The renamed binary
still has PowerShell as its embedded original name, so the rule's selection
matches and it would have fired. But the filename matches the exclusion, so the alert is suppressed, and the program runs. The detector built to catch the
masquerade is silent on the masquerade, using a disguise from its own public
allow-list.

Each experiment below tests one or more of these stages against real data.

\subsection{Experiment 1: how much of the surface is exploitable}\label{sub:exp1}

\textbf{What it does.} The four-part test is applied to the stratified sample of
209 path-valued exclusions, using the labels described in Section~\ref{sub:label}, and the
exploitable fraction is reported overall and by anchor class.

\begin{figure}[htbp]
\centering
\includegraphics[width=\linewidth]{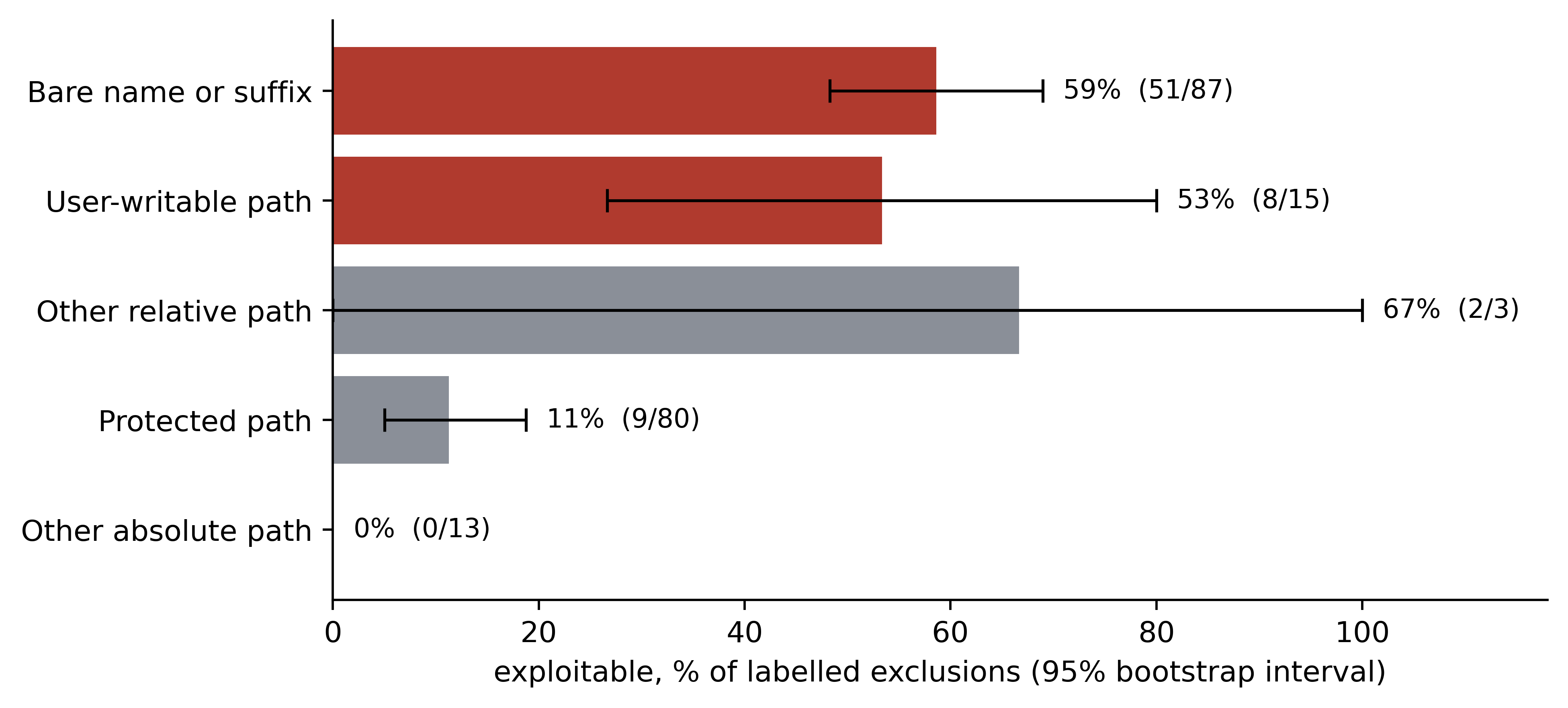}
\caption{Exploitable fraction by anchor class under the four-part test, with 95\% bootstrap intervals and counts.}
\label{fig:2}
\end{figure}

\textbf{What it found.} Of the 209 sampled exclusions, 198 could be decided. Under the four-part test, 70 of these 198 (35.4\%) are exploitable. A bootstrap
confidence interval on the fraction is about 29\% to 42\%. The fraction depends
strongly on cost (Figure~\ref{fig:2}, Table 3). Bare names are 59\% exploitable,
user-writable paths 53\%, and protected paths 11\%. The user-writable class is
small (15 items), and the relative-path class has only 3 items, so those rates are
uncertain. The two large classes are clearly separated. The bare-name rate has a
95\% bootstrap interval of [48\%, 69\%] and the protected-path rate [5\%, 19\%].
The protected-path cases are those where a signed program already in the protected
folder can be abused.

\textbf{How it justifies the blind spot.} Exploitability is concentrated exactly
where it is cheapest to use, and much lower where it would need privilege.
This is Stage 4 of the lifecycle, measured. Most real blind spots cost the
attacker nothing, which is what makes the defence in Section~\ref{sec:expiry}
target the cheap, long-lived tail.

\begin{center}\small
\begin{tabularx}{\textwidth}{@{}Y l l Y@{}}
\toprule
\textbf{Anchor class} & \textbf{Cost tier} & \textbf{Exploitable fraction} & \textbf{Reading} \\
\midrule
Bare name / suffix & tier-1 (free) & 59\% (51/87) & name your file accordingly \\
User-writable path & tier-1 (free) & 53\% (8/15) & place your file accordingly \\
Other relative path & tier-2 & 67\% (2/3) & sometimes free \\
Protected path & tier-3 (admin) & 11\% (9/80) & needs privilege \\
Other absolute path & tier-2 & 0\% (0/13) & effectively self-defending \\
\bottomrule
\end{tabularx}
\end{center}

\textbf{Table 3.} \emph{Exploitability is concentrated in the cheapest anchors and much lower for privileged ones.}

\textbf{Reliability (Experiment 3).} A headline that rests on judgement needs a reliability check. Table 4 reports the exploitable fraction
when the adjudicated labels are combined with the second rater's labels in different ways. The adjudicated value is 35.4\%. Even the most conservative rule, where both sets of labels must agree, still gives 28\%. So the exact fraction depends on how disagreements are resolved, from 28\% to 57\%, but under every rule more than a quarter of the path-valued exclusions are exploitable. The inter-rater
$\kappa$ of 0.29 is not careless labelling. It reflects a real difficulty in judging whether an attack keeps its utility. In adjudication, ties were resolved as not exploitable, which lowers rather than raises the reported fraction.

\begin{center}\small
\begin{tabularx}{\textwidth}{@{}Y l Y@{}}
\toprule
\textbf{Resolution rule} & \textbf{Exploitable fraction} & \textbf{Note} \\
\midrule
Both label sets say yes & 28\% & most conservative \\
Adjudicated labels & 35.4\% & the value reported \\
Second rater alone & 50\% & \\
Either label set says yes & 57\% & most liberal \\
\bottomrule
\end{tabularx}
\end{center}

\textbf{Table 4.} \emph{Exploitable fraction under different ways of combining the labels (Experiment 3).}

\subsection{Case studies: what makes an exclusion exploitable or safe}

Four short cases make ``exploitable'' and ``safe'' concrete, and show that cost,
not how dangerous the technique sounds, is what decides.

\textbf{Exploitable: a name-only allow-list entry.} A renamed-interpreter rule has a filter that ignores any image ending in \textbackslash rundll32.exe. An attacker copies a
signed PowerShell to rundll32.exe in a user-writable folder and runs it. The
binary's embedded original name is still PowerShell, so the selection matches.
The filename matches the exclusion, so the alert is suppressed. The script still
runs. All four conditions hold: reachable for free, utility retained,
non-neutralising, and it would have fired without the exclusion. This is a tier-1
blind spot read straight from the rule, and it is the case reproduced live in
Section~\ref{sub:labdemo}.

\textbf{Exploitable: a user-writable path.} A rule excludes a telemetry agent
that legitimately runs from a per-user AppData path. Because any user can write
under their own AppData, an attacker can place a renamed payload on that path and
inherit the exclusion with no privilege. Utility is retained, because the
location does not constrain what the binary does. This is why the user-writable
anchor is about as exploitable (53\%) as the bare-name anchor (59\%).

\textbf{Safe: a protected-path exclusion.} A masquerade rule excludes a specific
signed binary under C:\textbackslash Windows\textbackslash System32. To satisfy
it, an attacker must write to System32, which needs administrator rights, so the
exclusion is not reachable to an unprivileged attacker. It is tier-3, and scored
safe. This is why the protected-path rate in Figure~\ref{fig:2} is low (11\%):
cost, not the maintainer's intent, is what protects them.

\textbf{Safe: an exclusion that neutralises the attack.} A rule excludes a value
that can only be satisfied by taking an action that defeats the attacker's own
goal, for example forcing an interactive, user-visible path when the technique
needs silence. Here reachability may hold but utility does not, so it is scored
safe. These cases are the reason the test has four parts rather than one:
reachability alone is not exploitability.

Together the cases show that exploitability is decided by the anchor's cost and
the retention of utility, not by how dangerous the underlying technique sounds.
Cheap anchors, meaning names and user-writable paths, are the problem. Privileged
paths and self-defeating exclusions are mostly harmless. This is exactly why the
defence tested below targets the persistence of cheap exclusions, rather than the
existence of exclusions, which are necessary and cannot be abolished.

\subsection{Experiment 2: how large is the blind spot across the whole corpus}\label{sub:estimate}

\textbf{What it does.} The labelled sample gives the exploitable rate within each
anchor stratum. Projecting those rates onto the counts of path-valued exclusions
in the whole corpus gives a corpus-wide estimate. To avoid a single over-precise
number, the estimate is bootstrapped by resampling labels within each stratum
5,000 times.

\begin{figure}[htbp]
\centering
\includegraphics[width=\linewidth]{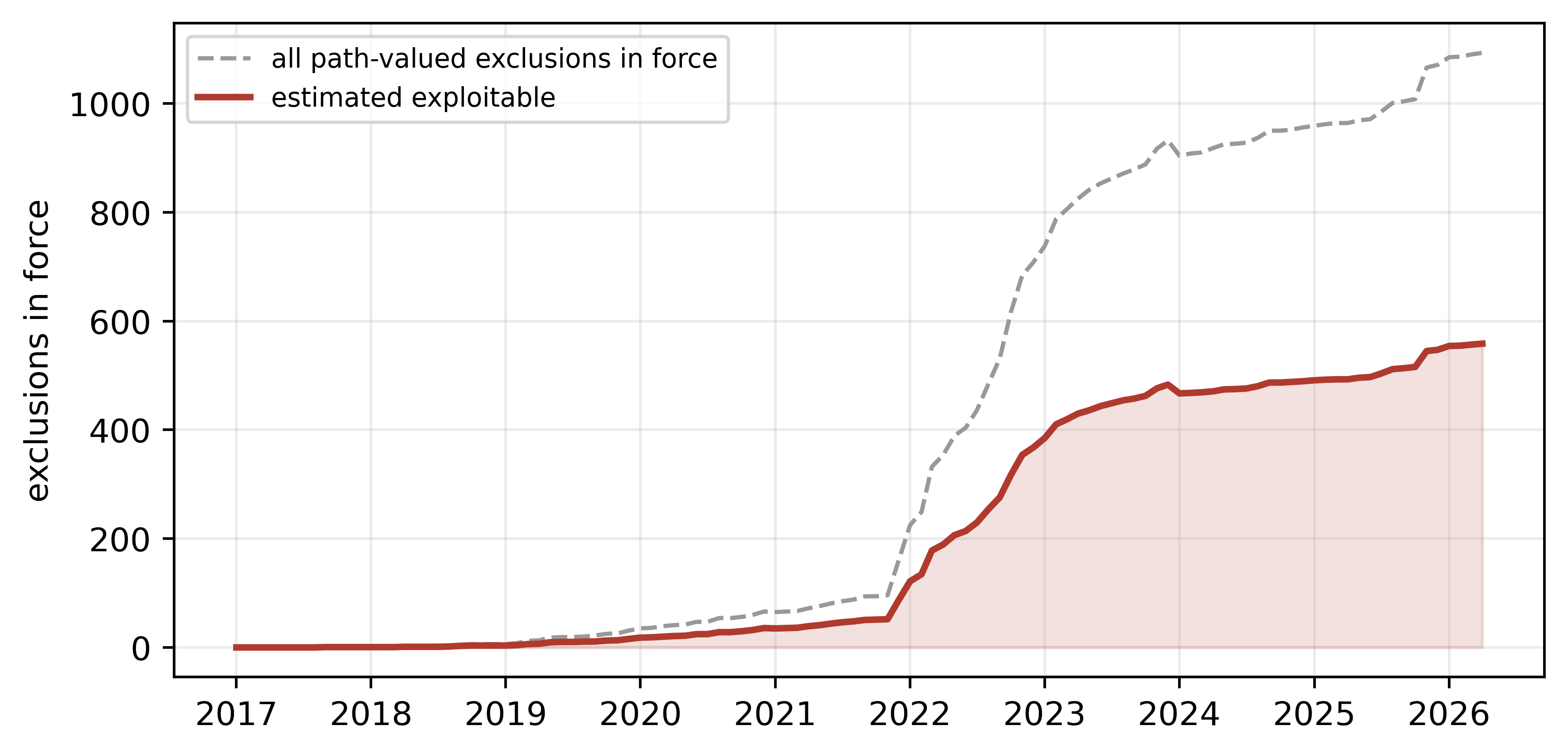}
\caption{Estimated exploitable exclusions in force over time, using the exploitable rate of each anchor class. Point estimate only.}
\label{fig:7}
\end{figure}

\textbf{What it found.} The estimate is about 1,971 exploitable values among 5,336 path-valued exclusion values, with a 95\% confidence interval of [1,648, 2,299]. This counts every value ever added. Figure~\ref{fig:7} applies the same rates to the exclusions in force each month, so its totals are smaller. This is a design-based
estimate from a stratified sample, not a census. The interval reflects the
sampling uncertainty, and the estimate rests mainly on the strata that were
labelled most heavily.

\textbf{How it justifies the blind spot.} The blind spot is not a handful of
cases. The estimate is well over a thousand, which suggests a general pattern and not a few isolated cases.

\textbf{Do exploitable exclusions persist longer? A careful null.} A natural
question is whether the exploitable exclusions are also the stickiest, so that
the ratchet preferentially keeps the dangerous ones. In this data the direction
is consistent with that idea. Exploitable exclusions were withdrawn less often
than safe ones, 1 of 43 (2\%) versus 4 of 55 (7\%), and lasted longer in the median, 840 versus 182 days. But the difference is not statistically
significant. A two-sided Fisher exact test on the withdrawal counts gives p about 0.38, because only a handful of withdrawals exist in either group. This is
reported as a suggestive observation, not a claim, and nothing in the paper is
built on it.

\subsection{The surface grows while the cost stays at its floor}\label{sub:grows}

\textbf{What it does.} This step replays the git history month by month and, for each month, counts the exclusions in force and records the cheapest tier available. It does this for the labelled exploitable rules, for all path-valued exclusions, and per technique.

\begin{figure}[htbp]
\centering
\includegraphics[width=\linewidth]{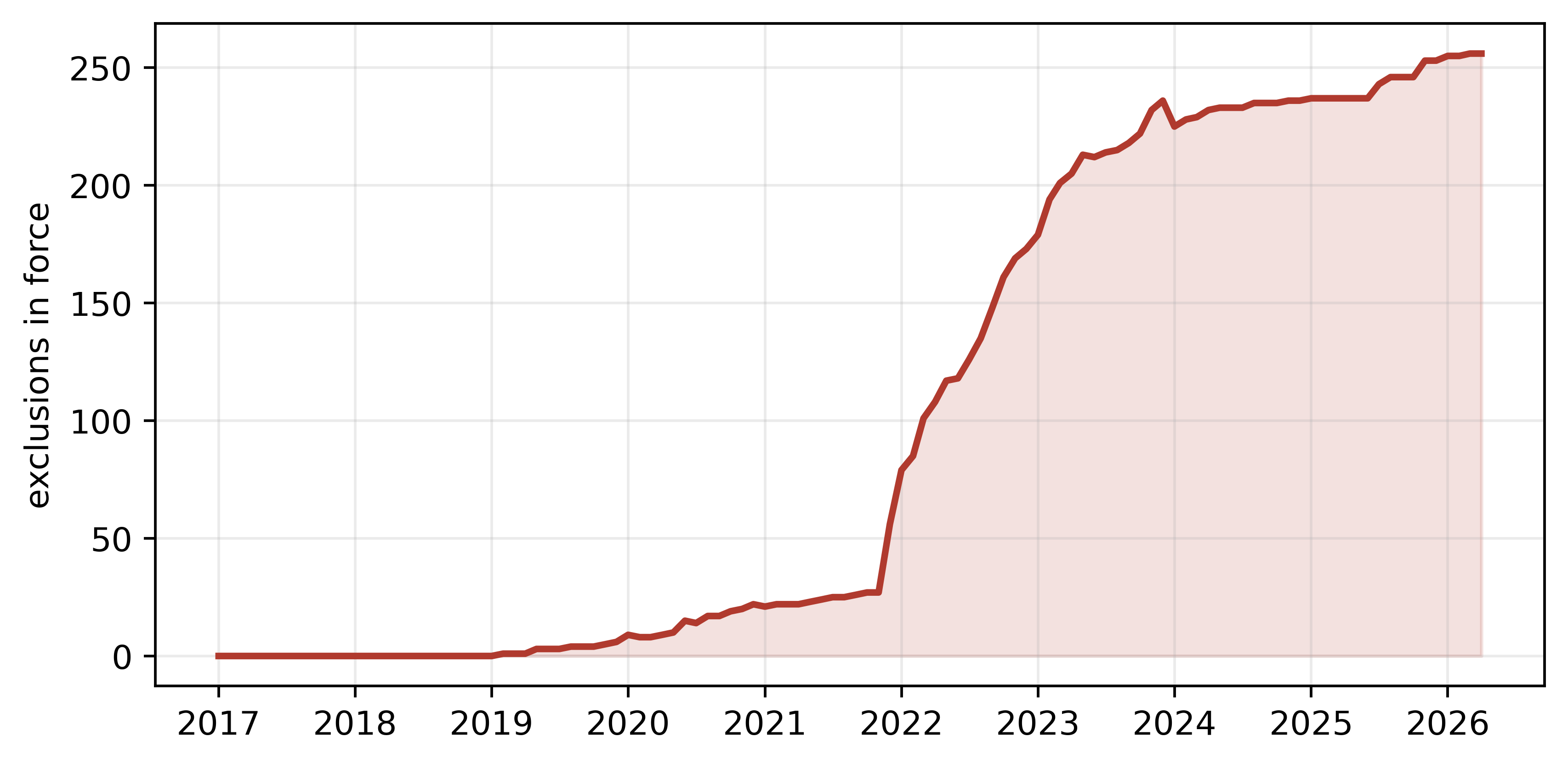}
\caption{The exploitable evasion surface in force over time: exclusions in force in the 43 rule lineages that have at least one exclusion labelled exploitable.}
\label{fig:3}
\end{figure}

\begin{figure}[htbp]
\centering
\includegraphics[width=\linewidth]{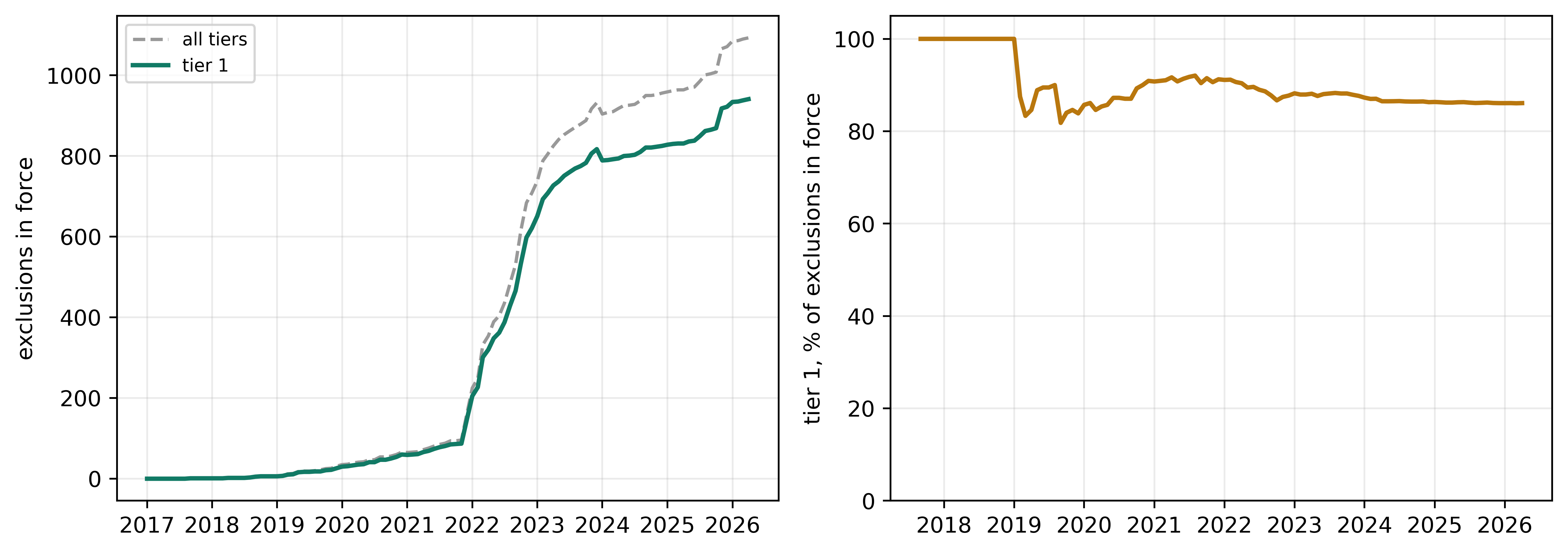}
\caption{Attacker cost over time, for all path-valued exclusions in force: number with a tier-1 anchor (left) and their share (right).}
\label{fig:4}
\end{figure}

\begin{figure}[htbp]
\centering
\includegraphics[width=\linewidth]{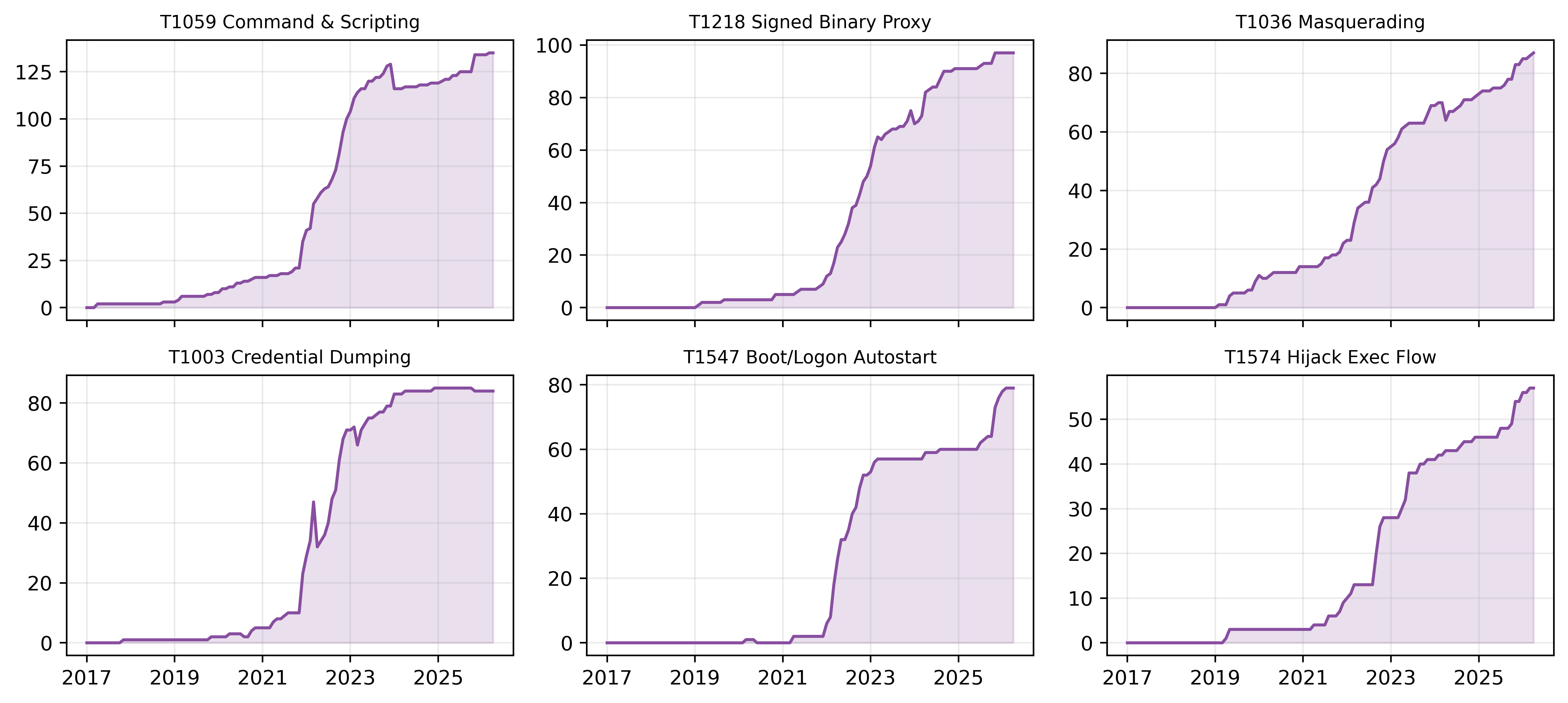}
\caption{All exclusions in force, for the six techniques with the most. The growth is broad and does not come from one technique.}
\label{fig:5}
\end{figure}

\begin{figure}[htbp]
\centering
\includegraphics[width=\linewidth]{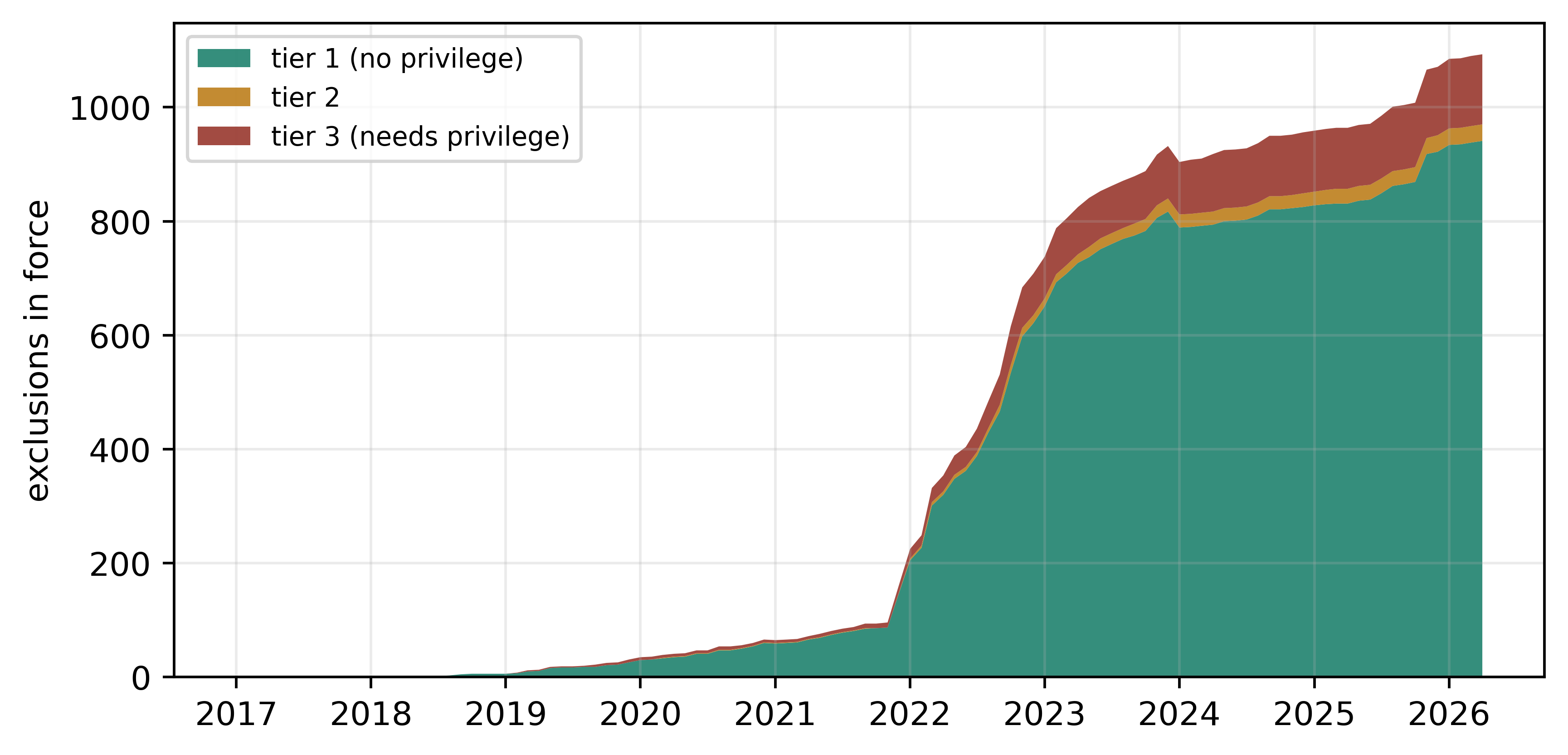}
\caption{Cost-tier composition of the in-force surface over time; the cheap tier dominates throughout.}
\label{fig:6}
\end{figure}

\textbf{What it found.} Over the nine-year window the exploitable surface grows
substantially, while the attacker's cost reaches its floor early and stays there.
Figure~\ref{fig:3} shows the surface in force rising across the period. Figure~\ref{fig:4} shows how many exclusions have the cheapest tier. Across the whole corpus it is tier-1 from September 2017 onward. At the snapshot, 941 of the 1,093 path-valued exclusions in force (86.1\%) come from a rule with a tier-1 anchor, which needs no privilege. This share covers all exclusions in force, not only the exploitable ones. A per-technique view
(Figure~\ref{fig:5}) shows the growth is broad, not driven by one technique, and the
cost-tier composition over time (Figure~\ref{fig:6}) shows that the cheap tier dominates throughout. The surface is net-growing rather than strictly increasing. 304
exclusions were withdrawn over the period, so the curve dips at times. The point is that it grows far faster than it shrinks, about 5.4 added for every withdrawal. The growth is not only due to a larger corpus: across all exclusions, the number in force rose from 6.8 per 100 active rules at the start of 2019 to 58.6 at the snapshot of 10 April 2026. The sharpest rise begins at the end of 2021. This paper did not investigate its cause, and a change in how rules were written at that time may explain part of it.

\textbf{How it justifies the blind spot.} This is the aftermath of the lifecycle,
measured. The defender cutting false positives feels more productive each year,
while the attacker gets more free options each year. It is the same act, read from
opposite sides.

\subsection{Reading the blind spot straight from the git log}

\textbf{What it does and found.} For both rules tested in the lab, the public
commit that introduced the evasive name can be found with one git search. In the
first rule, rundll32.exe was part of the filter from the first version, on 15 June
2019 (commit \texttt{1d2670888}). In the second, netsh.exe was added on 20 April
2020 (commit \texttt{7d437c296}), when the rule was extended to cover that
program. Neither name was added to quiet a false alarm. These two cases show that
a public filter can be read and used. They do not show how such a filter came
about.

\textbf{How it justifies the blind spot.} This is Stage 3, made literal. The
attacker's reconnaissance is a git log read. The blind spot and the moment it
opened are public, with no probing of a victim and no defender feedback channel.
Every new exclusion is a new, dated, readable evasion.

\subsection{Experiment 6: how common is the blind spot today}\label{sub:common}

\textbf{What it does.} To check the pattern is not an artefact of history, the
current SigmaHQ Windows corpus (commit \texttt{7e5653f48}, 22 December 2026) is scanned for the cheap tier-1 pattern. A purely
mechanical scan over-counts, because it can flag rename-detection rules, filters
whose cheap value is gated behind a protected path in the same block, and matches
in fields that do not name the acting binary. The scan here is therefore refined to count only a tier-1 anchor in an acting-binary field that is not gated by a protected path. Rename-detection rules are still included, and are reported separately. This refinement was shaped directly by feedback from the SigmaHQ
maintainers on an earlier, naive count.

\begin{figure}[htbp]
\centering
\includegraphics[width=\linewidth]{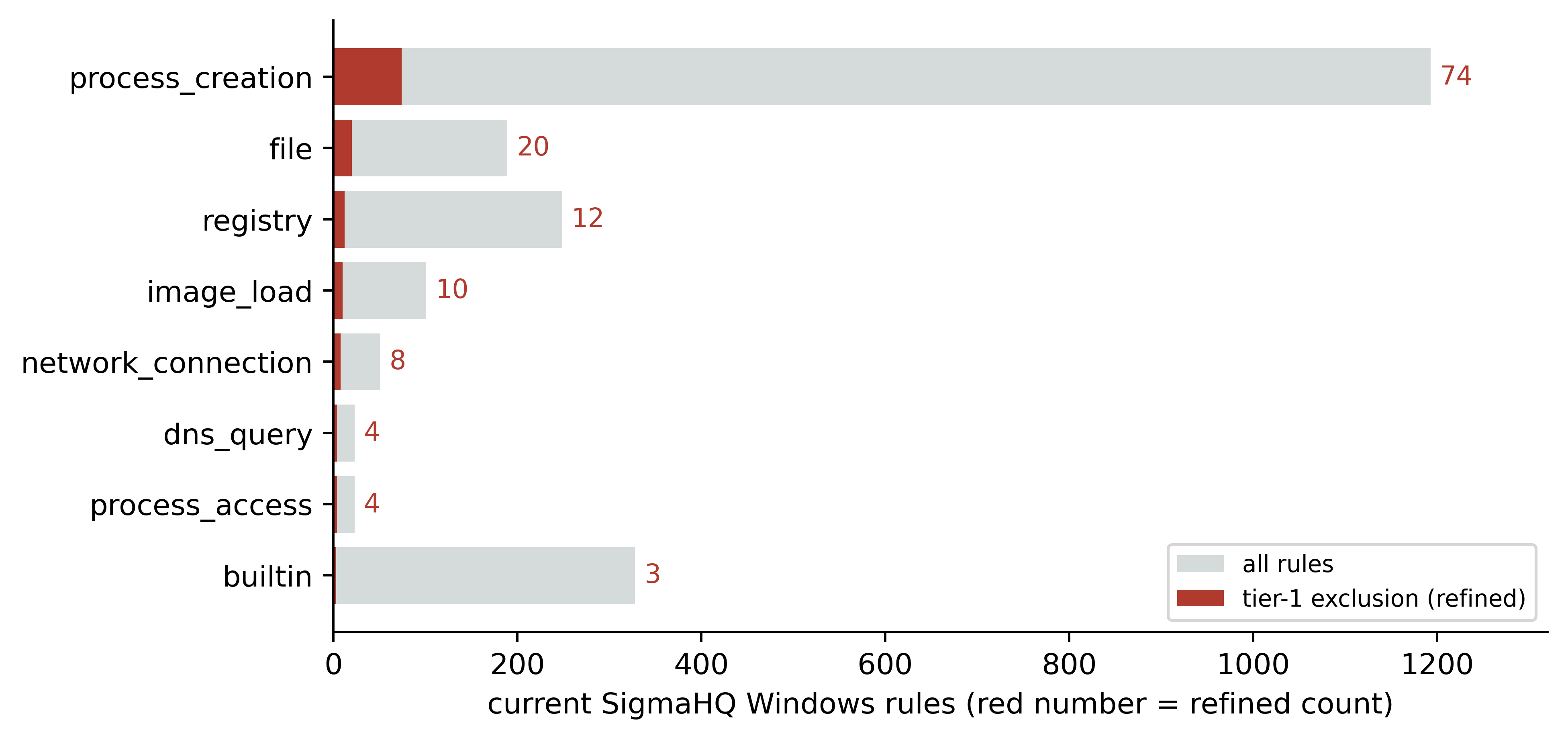}
\caption{Refined tier-1 exclusion count by rule category in the current corpus (eight largest categories).}
\label{fig:8}
\end{figure}

\textbf{What it found.} Of 2,426 Windows rules, 641 carry at least one exclusion.
After the refinement, 139 of these carry the cheap tier-1 pattern, about 22\% of
the excluded rules (Table 5, Figure~\ref{fig:8}). A naive scan that ignores the refinements flags 259. Of the 139, 37 are rename-detection rules, which leaves 102 others. For 127 of the 139, an evasion synthesiser reads a candidate filename directly from the rule's own exclusions. The other 12 exclude only a user-writable path. These names were generated automatically and were not all tested in the lab.

\textbf{How it justifies the blind spot.} The blind spot is live. More than a
hundred rules shipping today carry a freely-reachable version of it, spread
across process-creation, registry, file, image-load and other categories. This count is still an upper bound, because some filters have further conditions that an attacker must also meet. The more careful measure of exploitability is the 35.4\% from Experiment 1.

\textbf{External validation.} The specific reported cases were disclosed to the
SigmaHQ maintainers. They reviewed them, disputed part of the original count, and confirmed a real detection-logic gap in two renamed-binary rules, which they said they would fix. This paper treats the finding as a
measurement and a maintenance fix, consistent with the maintainers' position that
public rules are detection content rather than a security boundary.

\begin{center}\small
\begin{tabularx}{\textwidth}{@{}Y r r r@{}}
\toprule
\textbf{Category} & \textbf{Rules} & \textbf{With exclusion} & \textbf{Tier-1 (refined)} \\
\midrule
process\_creation & 1,193 & 279 & 74 \\
file & 189 & 58 & 20 \\
registry & 249 & 96 & 12 \\
image\_load & 101 & 64 & 10 \\
network\_connection & 51 & 29 & 8 \\
other categories & 643 & 115 & 15 \\
\textbf{All Windows (total)} & \textbf{2,426} & \textbf{641} & \textbf{139} \\
\bottomrule
\end{tabularx}
\end{center}

\textbf{Table 5.} \emph{Prevalence of the freely-reachable tier-1 exclusion
pattern in today's SigmaHQ Windows corpus, after the maintainer-informed
refinement (Experiment 6).}

\subsection{Experiment 5: the blind spot defeats a live rule}\label{sub:labdemo}

\textbf{What it does.} The whole chain is confirmed end to end in the isolated
VM, using the procedure of Section~\ref{sec:data}. A genuine signed binary is run
under a baseline name and an evasive name, and the real rule is applied to the
captured log offline.

\textbf{What it found.} A rule whose entire purpose is to catch renamed
interpreters goes silent when a genuine signed PowerShell is renamed to
rundll32.exe, a name on the rule's own allow-list, while the same binary under a
non-allow-listed name alerts as expected. A sibling rule for renamed utilities is
defeated the same way, renaming net.exe to netsh.exe (Table 6). In both cases
only the filename differs, no malware runs, and the verdict comes from the
genuine rule's own logic applied offline.

\textbf{How it justifies the blind spot.} This is Stage 5, shown against a
shipping rule. A blind spot read from public text defeats a real rule in
practice, not just on paper. Only these two rules were tested in the lab, and both belong to the same rename-detection family, so this shows that the evasion works, not how often it works. The filters in these two rules are part of their design, so the test does not cover an exclusion that was added later to reduce noise.

\begin{center}\small
\begin{tabularx}{\textwidth}{@{}Y l Y Y@{}}
\toprule
\textbf{Rule (SigmaHQ)} & \textbf{Technique} & \textbf{Baseline name $\rightarrow$ result} & \textbf{Evasive name $\rightarrow$ result} \\
\midrule
Renamed highly-relevant binary & T1036.003 & defnotpwsh.exe $\rightarrow$ ALERTS & rundll32.exe $\rightarrow$ SILENT \\
Binary rename (utilities) & T1036.003 & evilnet.exe $\rightarrow$ ALERTS & netsh.exe $\rightarrow$ SILENT \\
\bottomrule
\end{tabularx}
\end{center}

\textbf{Table 6.} \emph{Live lab results: the evasive name (on the rule's own
allow-list) is silent; only the filename differs (Experiment 5).}

\subsection{Experiment 7: the blind spot is not specific to one ruleset}\label{sub:general}

\textbf{What it does.} The same refined scan, with the same tier-1 definition, is
run over three SigmaHQ rulesets: the main Windows rules, threat-hunting, and emerging-threats. The scan recognises Windows filenames and paths only, so Linux, macOS, network and cloud rules are not covered.

\textbf{What it found.} The pattern is not confined to the main Windows rules,
where 22\% of excluded rules carry it. It recurs at 28\% in the separate threat-hunting ruleset and at 12\% in the
emerging-threats ruleset (Table 7). 

\textbf{How it justifies the blind spot.} The rate is higher in the threat-hunting ruleset and lower in the emerging-threats ruleset. Both rulesets are small (16 and 7 matching rules), so the rates are rough. But the pattern appears in all three, which suggests that it is not limited to the main ruleset.

\begin{center}\small
\begin{tabularx}{\textwidth}{@{}Y r r r r@{}}
\toprule
\textbf{SigmaHQ ruleset} & \textbf{Rules} & \textbf{With exclusion} & \textbf{Tier-1 (refined)} & \textbf{\% of excluded} \\
\midrule
windows (main) & 2,426 & 641 & 139 & 22\% \\
threat-hunting (separate) & 141 & 57 & 16 & 28\% \\
emerging-threats (separate) & 475 & 56 & 7 & 12\% \\
\bottomrule
\end{tabularx}
\end{center}

\textbf{Table 7.} \emph{The tier-1 exclusion pattern across SigmaHQ rulesets,
refined counts (Experiment 7): it recurs in two separate rulesets.}

\subsection{Experiment 4: does exclusion expiry close the surface?}\label{sec:expiry}

\textbf{What it does.} The defence that follows from the analysis is not secrecy,
because the surface is already public and cannot be hidden. It is expiry. Every
exclusion carries a use-by date and must be re-justified when it expires, so that
the long-lived tail which drives the growing surface is periodically forced back
under review. Like most ``add a review step'' proposals, this could be dismissed
as untested, so it is tested on the history itself. The nine-year window is
replayed under a use-by policy of $N$ months: an exclusion that is not
re-justified within $N$ months lapses. Most of the exploitable exclusions in the sample are still in force at the snapshot, so expiry reaches them.

\textbf{What it found.} The simulation uses the first exclusion in each of the 43 rule lineages labelled exploitable, of which 40 are still in force at the snapshot. If nothing is renewed, a twelve-month date leaves 1 of the 40, and so does a twenty-four-month date (Table 8). This is a best case for security, because it assumes that no exclusion is renewed.

The review cost was measured across the 1,584 added exclusions whose lifetime could be tracked, and it depends on the same assumption. If nothing is renewed, each exclusion is reviewed once, which is about 141 reviews a year for a twelve-month date. If everything is renewed, each exclusion comes back every year, and the final year alone needs 1,230 reviews. The real cost lies between these two. A longer period lowers it: a twenty-four-month date needs at most 587 reviews in the final year.

\textbf{How it closes the blind spot.} The reductions are an upper bound, because
genuinely necessary exclusions would be re-justified and kept, so the surface
would not fall to zero. The point is that the policy acts specifically on the
long-lived, un-reviewed tail that an attacker relies on, and that both the benefit and the cost depend on how strictly renewals are judged.

\begin{center}\small
\begin{tabularx}{\textwidth}{@{}Y Y Y Y@{}}
\toprule
\textbf{Expiry policy} & \textbf{Exploitable, still in force (nothing renewed)} & \textbf{Reviews a year (nothing renewed)} & \textbf{Reviews in the final year (everything renewed)} \\
\midrule
None (actual history) & 40 & n/a & n/a \\
6-month use-by & 0 & 156 & 2,553 \\
12-month use-by & 1 & 141 & 1,230 \\
24-month use-by & 1 & 129 & 587 \\
\bottomrule
\end{tabularx}
\end{center}

\textbf{Table 8.} \emph{Retrospective simulation of exclusion expiry on the
nine-year history (Experiment 4). The first two result columns assume that nothing is renewed, and the last assumes that everything is.}

\subsection{Putting it together}

Across the seven experiments most of the five-stage story is supported by data. Exclusions are added and rarely removed. About a third of the labelled exclusions are exploitable, concentrated in the cheapest anchors
(Experiments 1 and 3). They are estimated to number well over a thousand
(Experiment 2). The surface grows while the attacker's cost stays at its floor.
More than a hundred rules shipping today carry the pattern (Experiment 6), it
defeats a real rule in the lab (Experiment 5), and it recurs across three SigmaHQ rulesets (Experiment 7). The defender's routine tuning
is, in aggregate, a growing and readable supply of evasions. Because the surface
is public and net-growing, secrecy cannot help it. The remedy is to break the
persistence stage, by giving exclusions a use-by date so the long-lived tail an
attacker relies on is forced back under review. Experiment 4, above, shows that
a twelve-month use-by date leaves 1 of 40 labelled exploitable cases if nothing is renewed, and that the review cost rises with the number of renewals. What this means for detection engineering, and how
far it generalises, is taken up next.

\section{Discussion}\label{sec:discussion}

\subsection{What the result means for detection engineering}

The uncomfortable core of the result is an asymmetry of experience. Each year,
defenders cut more false positives and feel more productive. Each year, the
attacker's job gets easier, because the same act leaves behind more documented blind spots that cost nothing to use. The contribution of this paper is to make that asymmetry
measurable, and to show it is not a flaw in any one rule but a property of
maintaining detection content in the open.

The remedy is not to stop tuning, because tuning is necessary. It is to treat an
exclusion as a liability with a lifetime, rather than a permanent fact. In
practice, maintainers of public detection content can attach review dates to
filters, keep a per-rule blind-spot budget, and prefer anchors that are expensive
to adopt, such as binary signatures or protected paths, over cheap ones such as
bare names. Each of these can be measured against the growth curve this paper
provides.

\subsection{How far the result generalises}\label{sub:gensigma}

Two questions decide how far the result reaches: whether public rules stand in
for deployed ones, and whether the pattern is specific to Sigma.

On the first, public rules are not deployed rules. A SOC may tune rules locally,
and may run EDR, application allow-listing, or behavioural analytics that catch a
renamed binary even when the Sigma rule does not. Two things keep the result meaningful. SigmaHQ is the shared starting point that many teams inherit and
adapt, so the public surface is the attacker's most portable target, the one that
needs the fewest assumptions about any specific victim. And the live
demonstration applies the genuine rule's own logic, so within the scope of that
rule the evasion is real rather than hypothetical. The claim is not that every
exploitable exclusion defeats every real deployment. The claim is that the
public, readable surface is large, cheap, growing, and measurable, and that
defenders can close it.

On the second, nothing in the mechanism is specific to Sigma. Any
detection-as-code ecosystem that is public, version-controlled, and tuned by
adding exclusions has the same structure. This includes YARA, Splunk and Elastic
detection repositories, and cloud-provider rule sets. Experiment 7 shows the pattern recurring across three SigmaHQ rulesets. Whether it holds in other ecosystems is left for future work.

\subsection{Recommendations for practitioners}

The analysis yields concrete, low-cost actions for anyone maintaining public
detection content.

\begin{itemize}
\item \textbf{Attach a review date to every exclusion} and re-justify it on
expiry. The simulation (Section~\ref{sec:expiry}) shows the trade-off: strict renewal removes most of the exploitable surface, while renewing everything costs over a thousand reviews a year for this corpus.
\item \textbf{Keep a per-rule blind-spot budget.} To add a new exclusion, retire
an old one, so the in-force surface cannot only grow.
\item \textbf{Prefer expensive anchors.} Where a choice exists, exclude on a
binary signature or a protected path rather than a bare filename or a
user-writable path, since the latter are tier-1 and free for an attacker to
adopt.
\item \textbf{Audit cheap exclusions first.} Triage the name-only and
user-writable exclusions on sole-coverage rules before anything else, because
that is where exploitability concentrates (Figure~\ref{fig:2}).
\item \textbf{Measure your own surface.} The released scanner runs on Windows Sigma rules and reports tier-1 exclusions, with a candidate evasive name where one exists, so a team can see its own readable blind spots.
\end{itemize}

\subsection{Limitations}

The limitations follow the standard validity taxonomy.

\textbf{Construct.} The central judgement, whether the attack still works after
the exclusion is satisfied, is a matter of judgement and cannot be reduced to a mechanical check. One of the two raters is the author, who also knew the hypothesis, and the second rater alone gave a higher fraction (50\%). A labelling by people outside the project would make the result stronger.
This is partly offset by a rubric fixed before labelling, a second rater, a reported agreement, and a sensitivity analysis across resolution rules
(Experiments 1 and 3). The low $\kappa$ shows that judging retained utility is hard, and it is a real limit on the precision of the result. The adjudication is conservative. The structural
detector measures a narrowing, which is necessary but not sufficient for
exploitability. The four-part test, not the detector, decides it.

\textbf{Internal.} The detector does not see exclusions written through the newer
standalone Sigma filter objects, so over the final part of the window some
exclusions are invisible to it. This bounds the measurement to inline filters,
and, if anything, undercounts. Lineage tracking across renames can in rare cases
mis-join a rule's history. The canonicalization step and the released code let
others check specific cases.

\textbf{External.} Public rules are an upstream proxy for deployed detection, as
discussed above. Local customisation and other controls can close some of these blind spots, so the public surface does not show what works against a particular SOC. Experiment 7 shows the
pattern generalises across three SigmaHQ rulesets. A rigorous
cross-ecosystem count, over Elastic and Splunk, remains future work.

\textbf{Conclusion.} Corpus-wide totals are design-based estimates from a
stratified sample, reported with bootstrap confidence intervals rather than as a
census (Experiment 2), and the headline fraction is reported with its own
interval (Section~\ref{sub:exp1}). The observation that exploitable exclusions
persist longer is consistent in direction but does not reach statistical
significance (p about 0.38), so it is reported as suggestive only. The live lab tests only two rules, and in both the filter is part of the rule's design. A lab test of exclusions that were added later to reduce noise is left for future work.

\section{Ethics and Open Science}

Everything in the lab is benign. Genuine signed binaries are copied to different
names and launched harmlessly in a network-isolated VM, and the rule's own logic
is applied offline to the captured log. No malware runs, no exploit is used, and
nothing leaves the VM. The specific named, currently-shipping exclusions were
disclosed to the SigmaHQ maintainers before public release. The maintainers reviewed the report, confirmed a real detection-logic gap in two renamed-binary rules, and said they would fix it. They closed the advisory without publication, consistent with their position that public rules are
detection content rather than a security boundary. The detector, the
exploitability worksheet and scoring code, the temporal and corpus-wide scripts,
the current-corpus scanner, and the evasion synthesiser are public at \url{https://github.com/sudaroli1/tuned-to-fail} and are also provided as supplementary material, so that
the main results can be reproduced, and so that defenders can run the
same measurement on their own detection content.

\section{Conclusion}

Quieting a noisy detection rule is necessary, and each exclusion a SOC adds is
reasonable on its own. The problem appears when the rules are public and their
history is open. The exclusions then become a documented, dated, and growing list
of blind spots that an unprivileged attacker can read and use, while the
defender, cutting false alarms, feels more productive every year.

This paper did five things. It defined when an exclusion is genuinely
exploitable, rather than merely reachable. It measured that about a third of the
path-valued surface is exploitable, and that the exploitable part is
overwhelmingly cheap. It estimated the corpus-wide size of the blind spot, with
stated uncertainty. It demonstrated the evasion against rules shipping today, in
an isolated lab, and showed the pattern is common across the current corpus and
across three SigmaHQ rulesets. And it tested a fix, exclusion expiry,
on the nine-year history, showing how much a use-by date could remove and what it would cost in reviews.

The future directions are clear. The same measurement should be run on other
public detection ecosystems, such as YARA, Splunk, and Elastic, to see whether
the same asymmetry appears. The expiry mechanism should be built into a real
maintainer workflow and measured in practice, to confirm that it reduces the
attacker-readable surface without adding to the false-positive load it is meant
to relieve. The broader goal is simple to state. The attacker's reconnaissance is
a git log, and the defender's remedy is to stop letting blind spots live forever.

\section*{CRediT authorship contribution statement}
\textbf{Sudaroli Dhananjeyan:} Conceptualization, Methodology, Software, Investigation, Data curation, Formal analysis, Writing (original draft), Writing (review and editing).

\section*{Declaration of competing interest}
The author declares no known competing financial interests or personal relationships that could have appeared to influence the work reported in this paper.

\section*{Declaration of generative AI and AI-assisted technologies in the manuscript preparation process}
The author formulated the research problem, designed the original study, and decided which experiments to carry out and report. Anthropic's Claude was used in this work as follows.

\textbf{Experiments and code.} Claude was used to write and debug the scripts for the experiments, including the script that checked the fourth condition and the script that draws all the figures. The data figures are computed directly from the study data by that script. Claude also suggested some of the follow-up analyses, including the rater sensitivity analysis and the expiry simulation, and the author chose which of them to include.

\textbf{Labelling.} Claude was not used to assign the two raters' labels. It was used to help the author settle 23 of the 69 disagreements between the raters (Section~\ref{sub:label}).

\textbf{Writing.} The author dictated the flow of the paper, much of its content, and instructions on how it should be written. Claude was used to turn this dictation into formatted text, and to draft and revise the text under the author's direction.

The author reviewed the output and takes full responsibility for the content of the publication.

\section*{Data and code availability}
The SigmaHQ corpus analysed in this study is publicly available. The suppression detector, the exploitability labelling worksheet and scoring code, the temporal and corpus-wide analysis scripts, the current-corpus scanner, and the evasion synthesiser are publicly available at \url{https://github.com/sudaroli1/tuned-to-fail}. The same files are provided as supplementary material (Supplementary File 1, code and data). One script recomputes the reported numbers and compares them with the paper. Three things need more than the package: the agreement value before adjudication, because the first rater's original labels were not kept; the detection step, which uses the prepared data of Long and Evans (2026); and the lab tests, which need a Windows virtual machine.

\section*{Funding}
This research did not receive any specific grant from funding agencies in the public, commercial, or not-for-profit sectors.

\section*{Acknowledgements}
The author thanks Gladson for his work as the second rater, who labelled the sample of exclusions used in this study.

\section*{References}
{\sloppy

\noindent Alahmadi, B. A., Axon, L., \& Martinovic, I. (2022). 99\% False Positives: A Qualitative Study of SOC Analysts' Perspectives on Security Alarms. Proceedings of the 31st USENIX Security Symposium, 2783--2800. \url{https://www.usenix.org/conference/usenixsecurity22/presentation/alahmadi}

\noindent Axelsson, S. (2000). The Base-Rate Fallacy and the Difficulty of Intrusion Detection. ACM Transactions on Information and System Security, 3(3), 186--205. \url{https://doi.org/10.1145/357830.357849}

\noindent Dhananjeyan, S., \& Kumaran, U. (2026). The Exclusion Ratchet: False-Positive Suppression Accumulates and Persists in Detection Rule Repositories. Preprint, arXiv:2608.31062. \url{https://doi.org/10.48550/arXiv.2608.31062}

\noindent Fogla, P., Sharif, M., Perdisci, R., Kolesnikov, O., \& Lee, W. (2006). Polymorphic Blending Attacks. Proceedings of the 15th USENIX Security Symposium, 241--256.

\noindent GTFOBins. (2024). GTFOBins: Unix Binaries to Bypass Local Security Restrictions. \url{https://gtfobins.github.io/} (accessed 29 December 2026).

\noindent Klein, J. P., \& Moeschberger, M. L. (2003). Survival Analysis: Techniques for Censored and Truncated Data (2nd ed.). Springer. \url{https://doi.org/10.1007/b97377}

\noindent Kokulu, F. B., Soneji, A., Bao, T., Shoshitaishvili, Y., Zhao, Z., Doup\'e, A., et al. (2019). Matched and Mismatched SOCs: A Qualitative Study on Security Operations Center Issues. Proceedings of the 2019 ACM SIGSAC Conference on Computer and Communications Security, 1955--1970. \url{https://doi.org/10.1145/3319535.3354239}

\noindent LOLBAS Project. (2024). Living Off The Land Binaries, Scripts and Libraries. \url{https://lolbas-project.github.io/} (accessed 29 December 2026).

\noindent Long, M., \& Evans, D. (2026). Evolution of Log-Based Detection Rules in Public Repositories. Preprint, arXiv:2605.05383. \url{https://doi.org/10.48550/arXiv.2605.05383}

\noindent Royston, P., \& Parmar, M. K. B. (2013). Restricted mean survival time: an alternative to the hazard ratio for the design and analysis of randomized trials with a time-to-event outcome. BMC Medical Research Methodology, 13, 152. \url{https://doi.org/10.1186/1471-2288-13-152}

\noindent SigmaHQ. (2024). Sigma: Generic Signature Format for SIEM Systems [software]. \url{https://github.com/SigmaHQ/sigma} (accessed 29 December 2026).

\noindent Strom, B. E., Applebaum, A., Miller, D. P., Nickels, K. C., Pennington, A. G., \& Thomas, C. B. (2020). MITRE ATT\&CK: Design and Philosophy. The MITRE Corporation.

\noindent Sundaramurthy, S. C., Bardas, A. G., Case, J., Ou, X., Wesch, M., McHugh, J., et al. (2015). A Human Capital Model for Mitigating Security Analyst Burnout. Proceedings of the Eleventh Symposium on Usable Privacy and Security, 347--359. \url{https://www.usenix.org/conference/soups2015/proceedings/presentation/sundaramurthy}

\noindent Teuwen, K. T. W., Mulders, T., Zambon, E., \& Allodi, L. (2025). Ruling the Unruly: Designing Effective, Low-Noise Network Intrusion Detection Rules for Security Operations Centers. Proceedings of the 2025 ACM Asia Conference on Computer and Communications Security, 1428--1441. \url{https://doi.org/10.1145/3708821.3710823}

\noindent Tyagi, N. (2026). Static Quality Assessment of Sigma Detection Rules: Framework and Empirical Evaluation. Preprint, Zenodo. \url{https://doi.org/10.5281/zenodo.20371761}

\noindent Uetz, R., Herzog, M., Hackl\"ander, L., Schwarz, S., \& Henze, M. (2024). You Cannot Escape Me: Detecting Evasions of SIEM Rules in Enterprise Networks. Proceedings of the 33rd USENIX Security Symposium, 5179--5196. \url{https://www.usenix.org/conference/usenixsecurity24/presentation/uetz}

\noindent Vermeer, M., van Eeten, M., \& Ga\~n\'an, C. (2022). Ruling the Rules: Quantifying the Evolution of Rulesets, Alerts and Incidents in Network Intrusion Detection. Proceedings of the 2022 ACM Asia Conference on Computer and Communications Security, 799--814. \url{https://doi.org/10.1145/3488932.3517412}

\noindent Vermeer, M., Kadenko, N., van Eeten, M., Ga\~n\'an, C., \& Parkin, S. (2023). Alert Alchemy: SOC Workflows and Decisions in the Management of NIDS Rules. Proceedings of the 2023 ACM SIGSAC Conference on Computer and Communications Security, 2770--2784. \url{https://doi.org/10.1145/3576915.3616581}

\noindent Virkud, A., Inam, M. A., Riddle, A., Liu, J., Wang, G., \& Bates, A. (2024). How does Endpoint Detection use the MITRE ATT\&CK Framework? Proceedings of the 33rd USENIX Security Symposium, 3891--3908. \url{https://www.usenix.org/conference/usenixsecurity24/presentation/virkud}

\noindent Wagner, D., \& Soto, P. (2002). Mimicry Attacks on Host-Based Intrusion Detection Systems. Proceedings of the 9th ACM Conference on Computer and Communications Security, 255--264. \url{https://doi.org/10.1145/586110.586145}

\noindent Wang, X., Yang, X., Liang, X., Zhang, X., Zhang, W., \& Gong, X. (2024). Combating Alert Fatigue with AlertPro: Context-Aware Alert Prioritization Using Reinforcement Learning for Multi-Step Attack Detection. Computers \& Security, 137, 103583. \url{https://doi.org/10.1016/j.cose.2023.103583}

\noindent Yang, L., Chen, Z., Wang, C., Zhang, Z., Booma, S., Cao, P., et al. (2024). True Attacks, Attack Attempts, or Benign Triggers? An Empirical Measurement of Network Alerts in a Security Operations Center. Proceedings of the 33rd USENIX Security Symposium, 1525--1542. \url{https://www.usenix.org/conference/usenixsecurity24/presentation/yang-limin}

}